\documentclass[runningheads]{llncs}
\usepackage[T1]{fontenc}
\usepackage[switch]{lineno}

\usepackage{algorithm}
\usepackage[noend]{algpseudocode}
\usepackage{newtxtext}       %
\usepackage[varvw]{newtxmath}       

\usepackage{hyperref} 
\usepackage{cleveref}

\usepackage{booktabs,array}
\usepackage[table]{xcolor}
\usepackage{graphicx}
\newcommand{\newtodo}[3]{%
  \expandafter\newcommand\csname #1\endcsname[1]{%
    \textcolor{#3}{\textbf{TODO (#2): ##1}}%
  }%
}

\newtodo{rei}{Rei}{magenta}
\newtodo{deb}{Deb}{teal}
\newtodo{andrew}{Andrew}{violet}
\newtodo{nazli}{Nazli}{cyan}
\newtodo{eugene}{Eugene}{purple}
\newtodo{ophir}{Ophir}{brown}
\newtodo{all}{ALL}{red}

\begin{document}
%

\title{Audio Event Retrieval using Latent Sparse Terms}
%
%

\author{Reihaneh Iranmanesh\inst{1}\orcidID{0009-0002-9314-9551}\thanks{R. Iranmanesh and D. Chakraborty contributed equally to this work.} \and
Debashish Chakraborty\inst{2,3}\orcidID{0009-0000-8656-9406} \and
Andrew Yates\inst{2,3}\orcidID{000-0002-5970-880X} \and
Eugene Yang\inst{2,3}\orcidID{0000-0002-0051-1535} \and
William Walden\inst{2,3}\orcidID{0000-0002-4503-4146} \and
Reno Kriz\inst{2,3}\orcidID{0000-0002-0239-9989} \and
Alexander Martin\inst{2}\orcidID{0000-0002-8863-4002} \and
Ophir Frieder\inst{1}\orcidID{0000-0001-5076-8171} \and
Nazli Goharian\inst{1}\orcidID{0000-0002-6349-5237}} 

\authorrunning{R. Iranmanesh et al.}
\institute{Georgetown University, Washington DC 20057, USA \\
\email{\{rei,ophir,nazli\}@ir.cs.georgetown.edu}\\
\and
Johns Hopkins University, Baltimore, Maryland, USA
\and 
HLTCOE, Johns Hopkins University, Baltimore, Maryland, USA \\
\email{\{dchakra6,andrew.yates,eugene.yang,wwalden1,rkriz1,amart233\}@jhu.edu}
}
\maketitle              

\newcommand{\roast}{\textsc{ROAST}\space}

\begin{abstract}
Text-to-audio event retrieval matches natural-language queries against audio recordings. Current systems rely on dense embeddings, which standard inverted-index search cannot serve. We introduce \roast (\textbf{R}etrieval \textbf{O}ver \textbf{A}udio using latent \textbf{S}parse \textbf{T}erms), a post-hoc method that extracts a shared sparse vocabulary from a frozen audio-text encoder. We train a top-$k$ sparse autoencoder (SAE) on the encoder's embeddings and read each active feature as a latent term for BM25 retrieval. Despite training only on text, the learned vocabulary generalizes to audio embeddings and matches dense retrieval on three audio event retrieval benchmarks: Clotho, AudioCaps, and MECAT. We then expand each recording with automatically generated captions and fine-tune only the SAE with a contrastive relevance loss. The resulting sparse retriever surpasses its dense backbone by up to 6.0\% on Clotho, 3.1\% on AudioCaps, and 10.7\% on MECAT, and beats every baseline at every reported metric, while shrinking the index. We also compare three SAE objectives, namely text-only, joint audio-text, and group-sparse multimodal alignment, and show that explicit cross-modal alignment helps on out-of-domain data. To our knowledge, ROAST is the first method to extract a sparse, indexable vocabulary shared by text and audio from a frozen audio-text encoder, with no retraining of the encoder and no predefined vocabulary.
\end{abstract}

\section{Introduction}
\label{sec:intro}
\begin{figure}[htbp]
    \centering
    \includegraphics[width=\textwidth]{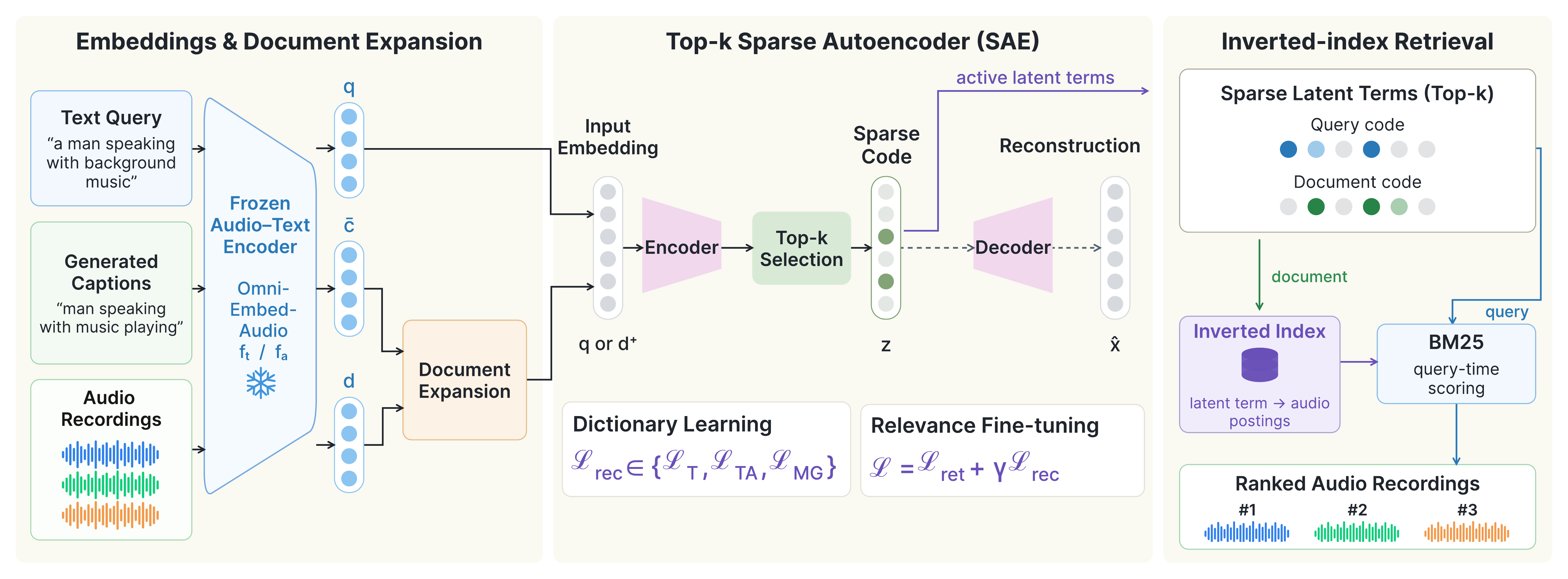}
    \caption{\textbf{Overview of ROAST. }A frozen audio–text encoder and a top-$k$ SAE map queries and audio documents to latent terms for retrieval. The query “a man speaking with background music” activates latent terms, while generated captions such as “man speaking with music playing” expand only the document side. The SAE is trained with reconstruction and relevance objectives. During retrieval, audio captions are queries, and audio recordings are the documents.}
    \label{fig:roast_overview}
\end{figure}

Audio event retrieval is a challenging problem: unlike speech, which can be transcribed and then searched as text, non-speech sounds like a door slam, a wet cough, or distant thunder are much harder to describe using natural language~\cite{mei2022beyond,koepke2022audio}. A common approach is to generate a caption for each recording with an audio-language model and run text retrieval over those captions \cite{liu2026robust}. However,  search is ultimately bound strictly to what a captioner chose to state, as the caption is written before the queries are known; thus whatever the captioner leaves out cannot be retrieved. Modern systems avoid this bottleneck by learning contrastive audio-text encoders that map both modalities into a shared dense space and rank recordings by vector similarity \cite{elizalde2023clap,wu2023laionclap,niizumi2024m2dclap,yoo2026oea}; these encoders are effective, but they return dense vectors, whereas standard search infrastructure is built on sparse representations and inverted indexes that are fast to serve and easier to inspect \cite{zobel2006inverted,bruch2024seismic}.

Building a sparse retriever directly on audio is, however, a nontrivial task: sparse text retrieval compares queries and documents in the same vocabulary space, whereas an aligned audio-text embedding space does not guarantee alignment after sparsification \cite{kaushik2026groupsparse}. LSAR \cite{li2026lsar} addresses this issue by mapping audio onto a predefined vocabulary space, but, as with captioning, a fixed vocabulary limits retrieval to concepts chosen in advance. A different line of work, \textit{Latent Terms} \cite{clavie2026latentterms}, suggests that this fixed vocabulary is not actually necessary. Sparse autoencoders (SAEs) can decompose dense embeddings into a small number of active features~\cite{gao2025topk}, and \textit{Latent Terms} shows that these features can be read as a latent vocabulary learned from the dense retriever itself. However, learning in such a way across modalities runs into the \textit{modality-split dictionary} problem \cite{kaushik2026groupsparse}: a query and its matching audio clip activate different sparse features, so the two learned representations land in disjoint sparse spaces. 

We therefore ask whether a state-of-the-art latent sparse retriever can be built for audio event retrieval under exactly the following constraints: no predefined vocabulary, no retraining of the audio-text encoder, and no captioning bottleneck. We introduce \roast (\textbf{R}etrieval \textbf{O}ver \textbf{A}udio using latent \textbf{S}parse \textbf{T}erms), a post-hoc approach that extracts a shared latent vocabulary from a frozen audio-text retriever by training a top-$k$ SAE over its shared embedding space and reading each active feature as a latent term, so the vocabulary is discovered from the embedding space itself. 

Across Clotho \cite{drossos2020clotho}, AudioCaps \cite{kim2019audiocaps}, and MECAT \cite{mecat2025}, three widely used audio event retrieval benchmarks, \roast matches and surpasses the dense backbone it was built on while supporting inverted-index search. We summarize our contributions as follows:
\begin{enumerate}
    \item We propose \textsc{ROAST}, a method that turns a dense audio-text embedding space into a shared latent vocabulary for inverted-index text-to-audio retrieval, without modifying the encoder or relying on a predefined vocabulary.

    \item We study how dictionary training and cross-modal feature alignment affect retrieval, comparing text-only, joint audio-text, and explicitly aligned multimodal SAE objectives.
    
    \item We show that, with document expansion and relevance fine-tuning, \roast outperforms its dense backbone by up to 6.0\% on Clotho, 3.1\% on AudioCaps, and 10.7\% on MECAT.
\end{enumerate}

\section{Related Work}
\label{sec:related-work}
\paragraph{Audio-Text Retrieval.}
Audio-text retrieval \cite{koepke2022audio} typically maps recordings and natural-language queries into a shared embedding space for vector retrieval \cite{elizalde2023clap}. Subsequent work has scaled training data and representation learning \cite{wu2023laionclap,niizumi2024m2dclap}, while recent studies analyze the geometry of audio-text embeddings \cite{oh2025svd} or instead use multimodal language models as retrieval encoders\cite{yoo2026oea}.
Despite these architectural differences, retrieval ultimately operates over dense vectors. \roast instead asks whether a frozen aligned audio-text embedding space can expose sparse, indexable retrieval terms.

\paragraph{Learned sparse and multimodal retrieval.}
Learned sparse retrievers such as SPLADE \cite{formal2021splade,lassance2024spladev3} represent queries and documents in a high-dimensional lexical space that can be served with inverted indexes. This paradigm has been extended across modalities: multimodal learned sparse retrieval \cite{nguyen2024mmlsr} maps non-textual inputs into a shared lexical space, while LSAR \cite{li2026lsar} learns sparse lexical representations specifically for audio retrieval. Efficient indexing methods \cite{bruch2024seismic} further exploit the structure of learned sparse representations. These approaches retain a predefined lexical vocabulary or train a model specifically to produce sparse representations. \roast instead discovers its latent vocabulary from an existing audio-text embedding space.
 
\paragraph{Caption-Only Retrieval.}
Generated captions, using audio-captioning models \cite{afnext}, provide a complementary textual view of audio: auxiliary captions can improve audio--text retrieval \cite{xin23c_interspeech}, while transcript-based audio retrieval has likewise motivated textual expansion \cite{watheqaudio}.
However, caption-only retrieval introduces a query-independent bottleneck: acoustic content not verbalized by the captioner cannot subsequently be matched by the text retriever. We evaluate caption-only retrieval as a baseline, but use captions as document-side expansion that complements rather than replaces the sparse latent terms.

\paragraph{Sparse Autoencoders as Vocabularies.}
Sparse autoencoders (SAEs) decompose dense representations into sparse  learned features \cite{bricken2023monosemanticity,huben2024sae,gao2025topk}.
\textit{Latent Terms} \cite{clavie2026latentterms} shows that such features can form a BM25-ready vocabulary for a frozen dense text retriever without retrieval supervision. Related work uses SAE concepts for sparse text retrieval \cite{park2025clsr}, BM25-style visual retrieval \cite{han2026bm25v}, and relevance-trained latent sparse retrieval \cite{formal2026learning}. While these results establish SAE features as viable non-lexical retrieval units, cross-modal retrieval additionally requires queries and documents to activate overlapping features.
SAEs tend to learn \textit{split dictionaries} even in aligned dense multimodal spaces, which group-sparse objectives \cite{kaushik2026groupsparse} explicitly reduce by encouraging paired modalities to share latent support. \roast connects these directions by asking whether SAE features can serve as BM25 terms for text-to-audio retrieval and directly testing whether explicit cross-modal sparse alignment improves retrieval. 
Concurrent work, PUMA \cite{attimonelli2026puma}, also sparsifies frozen multimodal embeddings post hoc with SAEs, but studies vision--language retrieval; \roast instead studies a learned latent vocabulary for BM25-indexed text-to-audio retrieval. To the best of our knowledge, we are the first to apply this approach to audio retrieval.

\section{ROAST}
\label{sec:methods}
\providecommand{\objT}{SAE-T}
\providecommand{\objTA}{SAE-TA}
\providecommand{\objMG}{MGSAE}

As shown in \Cref{fig:roast_overview}, \roast builds on a frozen contrastive audio--text encoder with text and audio towers, $f_t$ and $f_a$, that map a text query and an audio recording into a shared embedding space. We refer to the indexed audio recordings as \emph{audio documents}. At retrieval time, a dense retriever ranks audio documents by the cosine similarity between the query and audio embeddings. \roast replaces this dense scoring with sparse latent terms that can be served with a standard inverted index. It has three components: (1) \textbf{sparse dictionary learning}, which learns a latent vocabulary over the shared embedding space; (2) \textbf{document expansion}, which enriches each audio document with generated captions (i.e. text queries); and (3) \textbf{relevance fine-tuning}, which adapts the dictionary for retrieval.

\subsection{Sparse Dictionary Learning}
\label{sec:dict}

\paragraph{Sparse autoencoders.}

A sparse autoencoder (SAE) trained only for reconstruction can decompose these representations into a sparse latent vocabulary suitable for classical retrieval~\cite{clavie2026latentterms}. We apply this idea to a shared audio--text embedding space. Given a query or recording embedding $\mathbf{x}\in\mathbb{R}^d$, an SAE maps it to a sparse code $\mathbf{z}\in\mathbb{R}^m$ with $m\gg d$ and reconstructs $\hat{\mathbf{x}}$:
\[
\mathbf{z} = \Pi\bigl(W_{\mathrm{enc}}(\mathbf{x} - \mathbf{b}_0) + \mathbf{b}_{\mathrm{enc}}\bigr), \qquad \hat{\mathbf{x}} = W_{\mathrm{dec}}\mathbf{z} + \mathbf{b}_0,
\]
where $\Pi$ enforces sparsity by retaining only the $k$ largest activations, following the top-$k$ SAE formulation of~\cite{gao2025topk}. We refer to the columns of $W_{\mathrm{dec}}$ as \textbf{dictionary} vectors; the $m$ latent dimensions define a latent vocabulary $\mathcal{V}_L = \{1,\ldots,m\}$, and each $j \in \operatorname{supp}(\mathbf{z})$ with $\operatorname{supp}({z}) = \{j : z_j \neq 0\}$ is an active latent term for $\mathbf{x}$.

We distinguish the sparsity used to learn the dictionary, $k_{\mathrm{train}}$, from the sparsity used at retrieval time, $k_{\mathrm{index}}$. This lets a dictionary learned under one sparsity constraint expose more or fewer latent terms at retrieval time without retraining.

\paragraph{Dictionary objectives.} A reconstruction-only SAE on multimodal embeddings tends to learn \emph{split dictionaries}: features that activate for only one modality, so a query and its paired audio clip end up with disjoint sparse codes~\cite{kaushik2026groupsparse}. To test whether avoiding this split matters for retrieval, we compare three objectives. All use the same top-$k$ SAE and differ only in what the dictionary reconstructs. Let $\mathcal{X}_T = \{f_t(c)\}$ and $\mathcal{X}_A = \{f_a(a)\}$ be the query and audio embeddings of the training split, $B$ a batch, and $\ell(\hat{\mathbf{x}}, \mathbf{x}) = \tfrac{1}{n}\lVert \hat{\mathbf{x}}-\mathbf{x}\rVert_2^2$ the per-input reconstruction error.

\textbf{\objT{}} reconstructs queries only. At indexing time, the same SAE trained on queries is applied to clip embeddings, so transfer to audio relies on the alignment of the underlying $f_t, f_a$ space:
\begin{equation}
  \mathcal{L}_{\text{T}} = \frac{1}{|B|} \sum_{\mathbf{x} \in B} \ell(\hat{\mathbf{x}}, \mathbf{x}), \qquad B \subset \mathcal{X}_T.
\end{equation}

\textbf{\objTA{}} trains one shared dictionary on both modalities, with batches alternating between modalities. Text queries and audio clips are reconstructed from the same features, but nothing ties a query to its own clip:
\begin{equation}
  \mathcal{L}_{\text{TA}} = \frac{1}{|B|} \sum_{\mathbf{x} \in B} \ell(\hat{\mathbf{x}}, \mathbf{x}), \qquad B \subset \mathcal{X}_T \text{ or } \mathcal{X}_A.
\end{equation}

\textbf{\objMG{}}, a masked-group SAE~\cite{kaushik2026groupsparse}, trains on aligned pairs $(\mathbf{x}_t, \mathbf{x}_a)$ and directly encourages the text query and its clip to share features. It adds a group-sparse penalty over the pair,
\begin{equation}
  \mathcal{L}_{\text{MG}} = \frac{1}{|B|} \sum_{(\mathbf{x}_t, \mathbf{x}_a) \in B}
  \Bigl( \ell(\hat{\mathbf{x}}_t, \mathbf{x}_t) + \ell(\hat{\mathbf{x}}_a, \mathbf{x}_a) + \lambda \sum_{j=1}^{m} \sqrt{z_{t,j}^{2} + z_{a,j}^{2}} \Bigr),
\end{equation}
so placing activations on the \emph{same} feature costs less than splitting them across two, favoring features shared by a pair. \footnote{We set $\lambda = 0.05$ per \cite{kaushik2026groupsparse}.}

\paragraph{Latent-term retrieval.} To use the dictionary as an inverted index,
each active latent of a document becomes a term with an integer frequency,
\begin{equation}
  \mathrm{tf}_{j,d} = \max\bigl(1, \operatorname{round}(s \cdot z_{d,j})\bigr),
  \qquad j \in \operatorname{supp}(\mathbf{z}_d),
\end{equation}
where $s$ is a fixed scaling factor\footnote{We use $s=100$. Up to rounding, $s$ only affects the ranking through $k_1/s$, so it is not a
free parameter on top of $k_1$. We use the standard $k_1 = 1.2$ and $b = 0.75$ for BM25.}. The $\max$
operation keeps small activations as terms instead of rounding them to zero. Similar to Latent Terms \cite{clavie2026latentterms}, queries are represented by their active latent
features, each counted once, and documents are ranked with
BM25 over $\mathcal{V}_L$. BM25 suits our latents because their document frequencies
are word-like, falling as a power law in rank (exponent 0.95--1.08, $R^2$
0.76--0.89), as in Latent Terms~\cite{clavie2026latentterms}. Retrieval runs through a
standard inverted index, with no dense scoring at query time.

\subsection{Document Expansion}
\label{sec:expansion}

At indexing time, each audio document activates only the latent terms that fire for its single embedding. To broaden the latent terms activated per document, we blend each audio embedding with embeddings of new captions generated by an audio-language model, exposing the same audio through multiple descriptions. Given an audio recording $a$ with embedding $\mathbf{d} = f_a(a)$ and generated captions $c_1,\ldots,c_N$, we form a normalized caption representation
\begin{equation}
\bar{\mathbf{c}} = \frac{\sum_{i=1}^{N} f_t(c_i)}{\left\|\sum_{i=1}^{N} f_t(c_i)\right\|_2},
\end{equation}
and the expanded document representation
\begin{equation}
\mathbf{d}^{+} = \frac{\mathbf{d}+\beta\bar{\mathbf{c}}}{\|\mathbf{d}+\beta\bar{\mathbf{c}}\|_2}.
\end{equation}
The SAE then encodes $\mathbf{d}^{+}$ over $\mathcal{V}_L$. The weight $\beta$\footnote{We use $\beta = 0.5$.} controls how far the audio representation is shifted toward the caption representation.

\subsection{Relevance Fine-Tuning}
\label{sec:rft}

The dictionary is trained for reconstruction, not for retrieval, so the latent terms that best reconstruct an embedding are not necessarily the terms that best discriminate relevant from non-relevant documents. We close this gap by fine-tuning the SAE with relevance supervision while $f_a$ and $f_t$ stay frozen. Let $\mathbf{z}_{\mathbf{x}}$ denote the SAE encoding of embedding $\mathbf{x}$. Given a query embedding $\mathbf{q}_i$, its positive document embedding $\mathbf{d}^{+}_i$, and a candidate set $\mathcal{C}_i$ containing $\mathbf{d}^{+}_i$ and negatives, we optimize a contrastive retrieval loss\footnote{The inner product between sparse codes is a differentiable proxy for the BM25 scorer used at retrieval time. We use temperature $\tau=0.05$.}:
\begin{equation}
\mathcal{L}_{\mathrm{ret}} = -\frac{1}{|B|}\sum_{i\in B} \log \frac{\exp(\mathbf{z}_{\mathbf{q}_i}^{\top}\mathbf{z}_{\mathbf{d}^{+}_i}/\tau)}{\sum_{\mathbf{d}'\in\mathcal{C}_i} \exp(\mathbf{z}_{\mathbf{q}_i}^{\top}\mathbf{z}_{\mathbf{d}'}/\tau)}.
\end{equation}
As illustrated in \Cref{fig:roast_overview}, we combine this with the reconstruction loss $\mathcal{L}_{\mathrm{rec}} \in \{\mathcal{L}_{\text{T}},\allowbreak \mathcal{L}_{\text{TA}},\allowbreak \mathcal{L}_{\text{MG}}\}$ used to train the dictionary in \cref{sec:dict}, to keep the dictionary anchored to the learned latent structure\footnote{We use reconstruction weight $\gamma=0.1$.}:
\begin{equation}
\mathcal{L} = \mathcal{L}_{\mathrm{ret}} + \gamma\,\mathcal{L}_{\mathrm{rec}}.
\end{equation}

\section{Experimental Setup}
\label{sec:experimental-validation}
\subsection{Backbone Model}
We use OEA~\cite{yoo2026oea}\footnote{Specifically, \href{https://huggingface.co/JudeJiwoo/OEA-Nemo3B-Cl}{OEA-Nemo3B-Cl}.} as the frozen audio--text encoder in all experiments. OEA is a retrieval-oriented multimodal encoder built on a Nemotron-3B \cite{xu2025omni} multimodal LLM backbone, adapted with LoRA to map both text and audio into a shared 512-dimensional normalized representation space.

We evaluate on Clotho \cite{drossos2020clotho}, AudioCaps \cite{kim2019audiocaps}, and MECAT \cite{mecat2025}. Clotho and AudioCaps are the two standard audio-text retrieval benchmarks and are both in-domain for OEA and part of its training data. MECAT is sourced from web videos and has no overlap with OEA's training data, so it serves as an out-of-domain test of \roast's generalization.

\begin{table}[t]
\centering
\caption{\textbf{Dataset Characteristics. Clips:} number of audio clips (documents), \textbf{Captions:} number of reference captions (the queries, except for the development split,
whose captions train the dictionaries). \textbf{Length:} mean clip duration in seconds (range). \textbf{Words:} mean number of words per caption (whitespace-separated).}
\label{tab:data}
\small
\setlength{\tabcolsep}{4pt}
\begin{tabular}{@{}l l r r r r@{}}
\toprule
& & & & & \\
Split & Source & Clips & Length (s) & Captions & Words \\
\midrule
\multicolumn{6}{@{}l}{\emph{Training and Validation}}\\
\hspace{0.6em}Clotho dev. & Freesound & 2,893 & 22.5 (15--30) & 14,465 & 11.3 \\
\hspace{0.6em}Clotho val. & Freesound & 1,035 & 22.6 (15--30) & 5,175 & 11.4 \\
\addlinespace[3pt]
\multicolumn{6}{@{}l}{\emph{Test}}\\
\hspace{0.6em}Clotho eval. & Freesound & 1,045 & 22.4 (15--30) & 5,225 & 11.3 \\
\hspace{0.6em}AudioCaps test & AudioSet & 975 & 9.9 (2--10) & 4,875 & 10.3 \\
\hspace{0.6em}MECAT test & ACAV100M & 848 & 10.0 & 2,544 & 7.6 \\
\bottomrule
\end{tabular}
\end{table}

\subsection{Data}

\Cref{tab:data} summarises the data. We train the sparse dictionaries on the Clotho development split~\cite{drossos2020clotho} and select checkpoints on the Clotho validation split, from which we remove the 10 clips that share a Freesound source recording with a development or evaluation clip.
We evaluate on three test sets that move progressively away from the training data. The Clotho evaluation split is in-domain. 
The AudioCaps test split \cite{kim2019audiocaps} (975 clips, 4,875 queries) draws shorter clips (up to 10\,s) from AudioSet videos on YouTube; it is new to the dictionary but part of the data OEA was trained on~\cite{yoo2026oea}. The MECAT-Caption test subset~\cite{mecat2025}, which OEA uses as its leakage-free benchmark, is out-of-domain and new to both: its clips come from ACAV100M web videos, and its queries are short (7.6 words on average) and written by MECAT's multi-expert captioning pipeline.
\textit{Each query is one reference caption of a test clip, and that clip is its only relevant document.}

\subsection{\roast Recipe}

The three ingredients of \roast are as follows:

\paragraph{(1) Sparse dictionary learning.}
All dictionaries have $m=32{,}768$ latent features\footnote{We train for 80,000 steps with batches of 4,096 embeddings using AdamW with learning rate $3\times10^{-4}$.}. We train SAE-T, SAE-TA, and MGSAE with$k_{\mathrm{train}}\in\{32,64,128\}$, using three random seeds for each configuration following prior work \cite{gao2025topk,kaushik2026groupsparse}. At retrieval time, we use $k_{\mathrm{index}}=128$ for both queries and documents, with results reported in \Cref{tab:main-long}.

\paragraph{(2) Document expansion.}
We generate $N=5$ captions for every audio clip using Audio Flamingo Next (AF-next) \cite{afnext}. The captioner receives only the audio and is prompted to produce concise descriptions of audible content. Generated captions are embedded with $f_t$ and combined with the audio representation as described in Section~\ref{sec:expansion}.

\paragraph{(3) Relevance fine-tuning.}
Fine-tuning uses batches of 32 clips with one caption per clip. For each query, we sample 7 training clips from the 64 highest-ranked non-relevant clips under dense OEA and use those as negatives. 

\subsection{Baselines}
\label{sec:baselines}

We compare \roast against one direct audio-retrieval baseline and three
caption-only baselines. \textit{OEA-Audio} is the dense backbone from which \roast is derived and ranks clips by cosine similarity between the query and audio embeddings. The remaining baselines test whether the audio can instead be replaced by generated captions. Each receives five generated captions per clip, aggregated into a single document representation appropriate to the retrieval model. \textit{Caption-BM25} concatenates the captions and performs standard lexical retrieval. \textit{Caption-SPLADE} uses SPLADE-v3 \cite{lassance2024spladev3}, max-pooling the caption representations into a single learned sparse document vector. Finally, 
\textit{Caption-OEA} provides a dense semantic caption baseline by representing each clip with the mean of its OEA text-encoder caption embeddings and ranking it against the query by cosine similarity.

\subsection{Evaluation}

Each caption in Clotho, AudioCaps, and MECAT is paired with exactly one target clip. With only one relevant clip per query, Recall@$k$ reported in prior audio--text retrieval work~\cite{koepke2022audio,wu2023laionclap,niizumi2024m2dclap,yoo2026oea,li2026lsar} reduces to whether that clip appears in the top $k$, which is more precisely named Hit@$k$. We adopt the latter name and report Hit@1, Hit@5, and Hit@10; our Hit@$k$ values are directly comparable to the Recall@$k$ values of prior work. We additionally report MRR@10 to summarize rank quality across the three cutoffs in a single number. All metrics are averaged over three random seeds. We test significance against dense OEA with a one-sided paired $t$-test over queries, where \roast's outcome is the mean hit at rank $n$ over three seeds (and rank ties count against \roast). We correct across the 54 Hit@$k$ comparisons and, separately, the 18 MRR@10 comparisons in \Cref{tab:main-long} with Benjamini--Hochberg~\cite{benjamini1995} at $\alpha{=}0.05$.

\paragraph{Efficiency evaluation.}
We benchmark retrieval on the AudioCaps collection of 92,229 recordings using the 4,875 test captions as queries. We compare exact dense search (FAISS Flat), dense ANN (HNSW, IVF, and IVF-PQ), and \roast. All methods are evaluated one query at a time on one pinned CPU core with one search thread. We report serialized serving-index size, normalized to MB per million documents, and median search latency with [p5,p95] percentiles; encoding, index construction, and loading are excluded. 
Approximate indexes are additionally reported with top-$10$ agreement against exact retrieval under the same representation and scoring function.

\section{Results \& Analysis}
\label{sec:results}
We organize the results around four questions: (RQ1) how effective is ROAST compared with dense and caption-only retrieval baselines; (RQ2) how dictionary training and sparsity affect retrieval; (RQ3) how document expansion and relevance fine-tuning contribute to retrieval; and (RQ4) how efficiently the resulting sparse representations can be searched.

\providecommand{\objT}{SAE-T}
\providecommand{\objTA}{SAE-TA}
\providecommand{\objMG}{MGSAE}
\providecommand{\best}[1]{\textbf{#1}}
\providecommand{\grp}[1]{\multicolumn{10}{@{}l}{\emph{#1}}\\}
\providecommand{\ind}{\hspace{0.6em}}
\providecommand{\sig}{\rlap{\(^{\dagger}\)}}
\definecolor{roastrow}{gray}{0.93}

\begin{table}[t]
\centering
\renewcommand{\grp}[1]{\multicolumn{13}{@{}l}{\emph{#1}}\\}
\caption{\textbf{Text-to-audio retrieval results (Hit@\(k\) and MRR, \%). }Dense OEA retrieves directly from audio embeddings. Caption-only baselines retrieve using the five generated captions. All \roast variants use BM25 with dictionaries trained at \(k{=}32\) and indexed at \(k{=}128\). \objT{} and \objTA{} reconstruct text and text+audio embeddings; \objMG{} adds a group-sparse pairing loss. Frozen rows use the dictionary as trained; fine-tuned rows add relevance fine-tuning on Clotho caption-audio pairs. MRR is the mean reciprocal rank cut at rank 10. Reported \roast values are means over three seeds. Bold marks the best \roast result and underline marks the second-best \roast result in each column. \(^\dagger\):~significantly better than dense OEA (one-sided paired \(t\)-test over queries on the three-seed mean, Benjamini--Hochberg correction over the 54 Hit@\(k\) comparisons and, separately, the 18 MRR comparisons, \(\alpha{=}0.05\)).}
\label{tab:main-long}
\fontsize{6.5}{7.8}\selectfont
\setlength{\tabcolsep}{1.5pt}
\renewcommand{\arraystretch}{1.08}

\begin{tabular}{@{}l *{12}{r<{\hspace{2.2pt}}}@{}}
\toprule
&
\multicolumn{4}{c}{Clotho} &
\multicolumn{4}{c}{AudioCaps} &
\multicolumn{4}{c@{}}{MECAT} \\
\cmidrule(lr){2-5}
\cmidrule(lr){6-9}
\cmidrule(l){10-13}
System &
Hit@1 & Hit@5 & Hit@10 & MRR &
Hit@1 & Hit@5 & Hit@10 & MRR &
Hit@1 & Hit@5 & Hit@10 & MRR \\
\midrule

\grp{Dense backbone}
\ind OEA
& 21.65 & 47.23 & 60.36 & 32.60
& 35.41 & 68.82 & 81.62 & 49.57
& 7.08 & 23.11 & 32.82 & 13.85 \\

\midrule
\grp{Caption-only retrieval}
\ind BM25
& 8.06 & 21.26 & 30.09 & 13.89
& 12.78 & 33.42 & 46.75 & 21.84
& 5.19 & 16.16 & 24.17 & 9.98 \\

\ind SPLADE-v3
& 9.70 & 26.79 & 37.63 & 17.13
& 17.03 & 42.46 & 56.78 & 28.00
& 3.14 & 12.93 & 19.65 & 7.27 \\

\ind OEA text tower
& 17.24 & 40.40 & 53.30 & 27.25
& 30.97 & 63.14 & 76.94 & 44.64
& 7.39 & 21.97 & 32.35 & 13.70 \\

\midrule
\grp{\roast, frozen dictionary}
\ind \objT
& \underline{23.12}\sig & 48.71\sig & 61.41\sig & 34.08\sig
& \underline{36.25} & 68.75 & 81.05 & 50.12
& \best{8.11}\sig & 23.76 & 34.53\sig & \underline{14.97}\sig \\

\ind \objTA
& 22.34 & 47.63 & 59.94 & 33.07
& 35.53 & 68.33 & 80.54 & 49.44
& 7.69 & 23.68 & 34.36\sig & 14.68\sig \\

\ind \objMG
& 21.16 & 46.60 & 60.15 & 32.06
& 34.27 & 67.47 & 80.10 & 48.22
& \underline{8.03}\sig & \best{24.33}\sig & \best{35.32}\sig & \best{15.18}\sig \\

\midrule
\grp{\roast, relevance fine-tuned dictionary}
\ind \objT
& 22.94\sig & \best{49.19}\sig & \best{62.26}\sig & \best{34.20}\sig
& \best{36.49}\sig & \underline{69.74}\sig & 82.15 & \best{50.57}\sig
& 7.84 & 23.65 & 34.21\sig & 14.78\sig \\

\ind \objTA
& \best{23.23}\sig & 48.60\sig & 61.26\sig & \underline{34.11}\sig
& 36.21 & \best{70.21}\sig & \best{82.45}\sig & \underline{50.53}\sig
& 7.68 & 23.57 & 33.66 & 14.61\sig \\

\ind \objMG
& 22.86\sig & \underline{48.91}\sig & \underline{62.22}\sig & 34.03\sig
& 36.19 & 69.31 & \underline{82.37}\sig & 50.39\sig
& 7.85 & \underline{23.95} & \underline{34.58}\sig & 14.90\sig \\

\bottomrule
\end{tabular}
\end{table}

\subsubsection{RQ1: How effective is \roast for text-to-audio retrieval?} 

As shown in \Cref{tab:main-long}, \textbf{\roast improves over dense OEA on all three datasets}. The fine-tuned \objT{} dictionary (trained at $k{=}32$, indexed at $k{=}128$) gains 3.1--6.0\% across Hit metrics on Clotho and 2.3--10.7\% on MECAT, with the largest MECAT gain at Hit@1. Gains on AudioCaps are smaller at 0.6--3.1\%. MRR@10 moves in the same direction. On MECAT, frozen \objMG{} is the strongest system overall. Under the BH-corrected paired $t$-test ($\alpha{=}0.05$), all three fine-tuned SAE variants are significant at every metric for Clotho. On AudioCaps and MECAT, significance appears mainly at Hit@10 and MRR@10.

Every \roast variant also outperforms every caption-only baseline at every reported metric on every dataset. The OEA text tower uses the same backbone embeddings as \roast, yet still loses to it. \textbf{Retaining the audio signal matters:} retrieval over generated captions discards information that our latent-term systems, \objTA{} and \objMG{}, preserve.

\begin{figure}[t]
    \centering
    \includegraphics[width=0.9\linewidth]{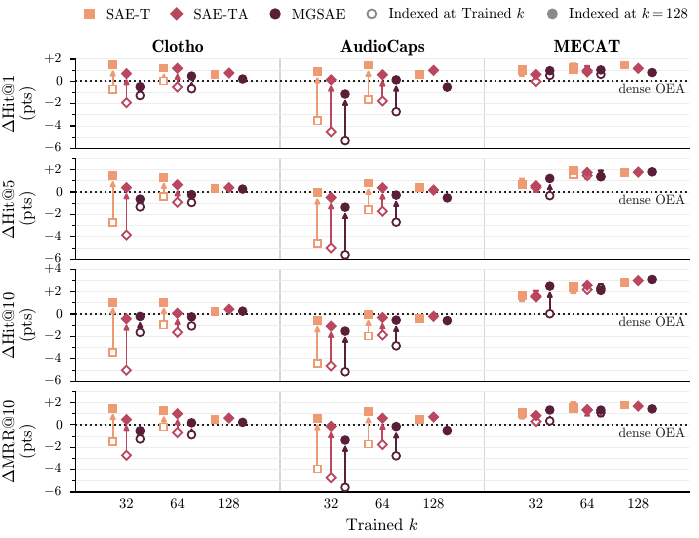}
    \caption{\textbf{Effect of train-time and index-time sparsity} for \textbf{frozen dictionaries}, shown as the change in Hit@$k$ and MRR relative to dense OEA.
    Open markers use $k_{\mathrm{index}}=k_{\mathrm{train}}$; filled markers
    re-index the same dictionary at $k_{\mathrm{index}}=128$. Upward arrows
    therefore measure the gain from exposing more latent terms at retrieval
    time without retraining the dictionary. Values are means over three seeds.}
    \label{fig:k-lift}
\end{figure}

\subsubsection{RQ2: How do the dictionary objective and dictionary sparsity affect retrieval?} \Cref{fig:k-lift} shows the performance of frozen \roast dictionaries relative to dense OEA, across different train-time and index-time $k$'s. \objT{} is strongest on Clotho and AudioCaps; \objMG{} is strongest on MECAT. \textbf{\roast works best when the dictionary is trained with a small $k$ and used with a larger $k$ at indexing.} A small $k$ encourages selective features during training, while a larger $k$ at indexing provides broader term coverage for retrieval. On Clotho and AudioCaps, dictionaries trained at $k\in\{32,64\}$ gain 2--5 Hit@10 percentage points when re-indexed at $k{=}128$, and match or beat dictionaries trained directly at $k{=}128$. This indicates that the dictionary generalizes beyond its training-time $k$: latent terms learned at a small $k$ remain useful when more are activated at inference, and the extra terms recover coverage without retraining. 

MECAT behaves differently: larger training $k$ is more effective, and re-indexing provides little additional gain. Its auto-generated queries (i.e., captions) are out of domain relative to the human-written queries of Clotho and AudioCaps, so the small-$k$ dictionary does not transfer and a larger training $k$ is needed.

\begin{figure}[t]
    \centering
    \includegraphics[width=\linewidth]{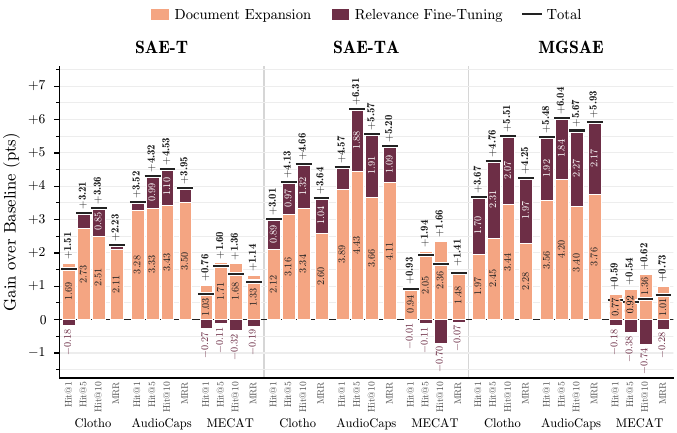}

\caption{\textbf{Retrieval Gains of \roast}. We indicate the source of the gain of \roast, for each dictionary objective (\objT{}=text sae, \objTA{}=text+audio sae, \objMG{}=masked-group sae; trained at $k{=}32$, indexed at $k{=}128$). Means over three seeds. Within each objective, bars are grouped by dataset (Hit@1, Hit@5, Hit@10, MRR). Bars show the change in Hit@$k$, in percentage points, relative to the objective's own \textbf{frozen dictionary}. Document expansion (light) adds the generated captions to the documents with the dictionary fixed; relevance fine-tuning (dark) then adapts the dictionary. Segments below zero are losses. The black tick is the net change. Baselines differ across each objective, so bar heights are not directly comparable (absolute values are in Table~\ref{tab:main-long}).}
    \label{fig:gain-bars}
\end{figure}

\subsubsection{RQ3: How do document expansion and relevance fine-tuning contribute to \roast?} \Cref{fig:gain-bars} splits each objective's gain over its own frozen dictionary without expansion ($k{=}32$, indexed at $k{=}128$) into two parts: document expansion and the additional gain from fine-tuning on Clotho relevance pairs. \textbf{Document expansion drives most of \roast's improvement across all three objectives, while relevance fine-tuning adds further gain on Clotho and AudioCaps but slightly hurts MECAT.}

Document expansion yields gains for every objective, dataset, and reported metric. The gain is largest for \objTA{} (3.3--4.4\% on Clotho and AudioCaps) and smallest for \objMG{} (0.8--2.4\%), with MECAT between the two on every objective. The generated captions do not add information beyond the audio; they re-express its content through the text tower of the shared embedding space. We hypothesize that this narrows the audio--text matching gap before sparsification: text descriptions expose query-compatible latent terms that are weak or absent when the audio embedding is used alone.

Relevance fine-tuning adds a further 0.5--2.3\% on Clotho and AudioCaps for \objT{} and \objTA{}, but hurts MECAT by up to 0.7\% across all metrics. Fine-tuning adjusts the dictionary using Clotho relevance pairs, so it learns the distinctions that matter for Clotho. These distinctions carry over to AudioCaps but not to the out-of-domain MECAT.
Fine-tuning also closes the gap between objectives, as the last three rows of \Cref{tab:main-long} show. After fine-tuning, \objT{}, \objTA{}, and \objMG{} fall within 0.4\% Hit@1 on Clotho, 0.3\% on AudioCaps, and 1\% on MECAT.

The three dictionaries start from different sparse representations, but fine-tuning trains them with the same retrieval loss while keeping a reconstruction term, which explains their similar final performance.

\subsubsection{RQ4: What efficiency--effectiveness tradeoffs does ROAST offer?}

\begin{figure}[t]
    \centering
    \includegraphics[width=\linewidth]{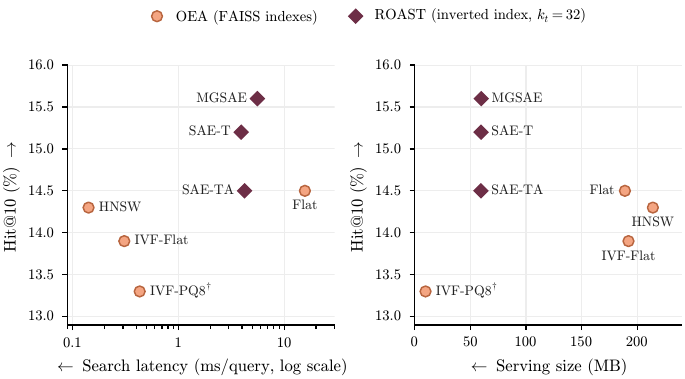}
    \caption{\textbf{Efficiency--effectiveness trade-offs} on 92,229 AudioCaps recordings: Hit@10 versus search latency (left, log scale) and serialized serving-index size (right). OEA uses FAISS indexes; \roast{} uses exact BM25 with fine-tuned dictionaries trained at $k_{\mathrm{train}}=32$.}
    \label{fig:efficiency}
\end{figure}

\Cref{fig:efficiency} compares storage and single-query search latency on the AudioCaps collection; the benchmarking setup is described in~\cref{sec:experimental-validation}. \textbf{\roast reduces both index size and exact-search cost relative to exhaustive dense scoring, while improving effectiveness.}

All three \roast variants score with BM25 over an inverted index in roughly 3\,ms per query, much faster than dense Flat search, while reaching higher Hit@10 than every OEA configuration. HNSW is the fastest method but is approximate and still falls below \roast in Hit@10; IVF-PQ8 reduces storage but drops over a point in Hit@10. On the storage side, Dense Flat and HNSW indexes exceed 150 MB; \roast indexes require roughly a third of that storage while achieving the highest Hit@10. $k_{\mathrm{index}}$ is also configurable; at 128, each document appears in at most 128 posting lists, so both storage and scoring scale with active terms rather than the full embedding dimension. \roast is the only configuration that simultaneously improves effectiveness, reduces latency, and reduces index size without approximate search.


\section{Conclusion}
\label{sec:discussion-conclusion}


We introduce ROAST, a post-hoc method that extracts a shared latent vocabulary from a frozen audio-text embedding space with a sparse autoencoder, without a predefined vocabulary or any change to the encoder. The vocabulary transfers from text to audio and, with document expansion and relevance fine-tuning, surpasses the dense backbone on Clotho, AudioCaps, and MECAT, and beats caption-only baselines at every metric. \roast also shrinks the index to a third of the dense size, is faster than exact dense search, and more accurate than approximate dense indexes. These results suggest that aligned multimodal encoders already contain the sparse structure needed for classical retrieval, and that post-hoc sparsification is a viable alternative to training sparse retrievers from scratch.


%
%

\bibliographystyle{splncs04}
\bibliography{mybibliography}

\end{document}